\documentclass[pdftex,onecolumn,useamsfonts]{pasj02}
\usepackage{amsmath,amsfonts,amssymb}
\usepackage{graphicx}
\usepackage{setspace}
\usepackage{siunitx,diffcoeff}
\usepackage{lipsum}
\usepackage[switch,mathlines]{lineno}
\usepackage{booktabs}
\usepackage{times,tgheros,inconsolata,mathptmx}

\usepackage[authoryear]{natbib}
\bibpunct{(}{)}{;}{a}{}{,}
\usepackage[colorlinks,allcolors=blue]{hyperref}
\usepackage[capitalise]{cleveref}

\RequirePackage{silence}
\DeclareMathAlphabet{\mathcal}{OMS}{cmsy}{m}{n}
\DeclareSIUnit\pixel{pix}
\DeclareSIUnit\electron{e^{-}}
\DeclareSIUnit\textarcsec{as}
\DeclareSIUnit\mas{\milli\textarcsec}
\DeclareSIUnit\uas{\micro\textarcsec}
\DeclareSIUnit\micron{\micro\meter}
\DeclareSIUnit\parsec{pc}
\DeclareSIUnit\kpc{\kilo\parsec}
\DeclareSIUnit\Rsun{R_\odot}
\DeclareSIUnit\Lsun{L_\odot}

\title{Analytical Estimates of Positional Precision in Least-Squares Profile Fitting}

\jyear{2026}
\Received{yyyy/mm/dd}
\Accepted{yyyy/mm/dd}
\Published{yyyy/mm/dd}

\author{
Ryou \textsc{Ohsawa}\altaffilmark{1, 2}\altemailmark
\orcid{0000-0001-5797-6010}
\email{ryou.ohsawa@nao.ac.jp}
}
\altaffiltext{1}{JASMINE Project, National Astronomical Observatory of Japan, National Institutes of Natural Science, 2-21-1 Osawa, Mitaka, Tokyo, Japan 181-8588}
\altaffiltext{2}{Astronomical Science Program, The Graduate University for Advanced Studies, SOKENDAI, 2-21-1 Osawa, Mitaka, Tokyo, Japan 181-8588}

\begin{document}
\maketitle

\begin{abstract}
We present a practical tool for rapidly estimating the statistical precision of positional measurements by least-squares profile fitting under idealized observing conditions. Assuming a known, symmetric, sufficiently well-sampled photon distribution function and a known expected source photon count, we derive a first-order analytical approximation to the variance of the positional estimate. The formulation accounts for uncorrelated contributions from stochastic photon fluctuations, uniform background noise, and flat-fielding errors. For Gaussian profiles, we provide a simpler expression that combines the three limiting noise regimes. Monte Carlo experiments with Gaussian profiles support the general variance predictions over the photon counts and noise parameters investigated. These expressions allow expected positional uncertainties to be evaluated without repeated simulations and profile fits, and help identify the noise sources that limit precision. We demonstrate their application to a hypothetical observing system with different incident spectra. The framework provides an idealized reference for comparing system configurations and translating scientific requirements into constraints on instrumental design.
\end{abstract}
\section{Introduction}
\label{sec:intro}

Astrometry is a powerful tool for investigating the origin and evolution of the Milky Way, since it can reveal the dynamics of individual stars in the Galaxy. Our view of the Galaxy has been drastically changed with the advent of the \textit{Gaia} mission \citep{gaia_collaboration_gaia_2016-1}. \textit{Gaia} is a survey satellite specifically designed for astrometry. It slowly rotates and scans the whole sky with two telescopes to define the reference system. The \textit{Gaia} catalogs \citep{gaia_collaboration_gaia_2016,gaia_collaboration_gaia_2018,gaia_collaboration_gaia_2023} have provided the positions and motions of stars with extreme precision, down to \qty{10}{\uas}, which has led to important discoveries of Galactic structures in phase space \citep{vincenzo_fall_2019,grand_dual_2020,antoja_phase_2023}. Other facilities have also contributed to modern astrometry. Although these facilities cannot establish an absolute frame of reference like \textit{Gaia}, they can precisely measure the relative positions of sources and estimate proper motions and parallaxes in the framework of small-field (differential) astrometry. The Hubble Space Telescope (HST) has taken advantage of its sharp images and has measured the proper motions and parallaxes of stars \citep{benedict_astrometry_2002,mclaughlin_hubble_2006,clarkson_stellar_2008,bellini_hubble_2014,banovetz_hubble_2023,niederhofer_hubble_2024}. As part of the VISTA Variables in the Via Lactea (VVV) survey \citep{saito_milky_2012,soto_milky_2013,minniti_milky_2014,alonso-garcia_milky_2018}, the VISTA telescope \citep{dalton_vista_2006} repeatedly observed the Galactic center region and produced astrometric catalogs \citep{contreras_ramos_proper_2017,smith_virac_2018,libralato_high-precision_2015,griggio_high-precision_2024}. Recently, Euclid's superb image quality has begun to enable high-precision stellar astrometry \citep{libralato_euclid_2024}.

Measuring source positions on digitized images is a basic step in optical and infrared astrometry. Widely used approaches include the windowed positional estimates provided by \texttt{Source Extractor} \citep{bertin_sextractor:_1996} and profile fitting with an effective point-spread function constructed from observed images \citep{anderson_toward_2000}. For observation planning and instrument design, it is useful to estimate the positional precision expected for a given source profile, photon count, and noise level. An approximation that can be evaluated directly from these quantities facilitates the exploration of different observing conditions and system specifications.

The aim of this paper is to provide a simple tool for rapidly estimating the precision achievable by least-squares profile fitting under idealized conditions. We consider three noise sources commonly encountered in optical and infrared imaging: stochastic photon fluctuations, uniform background noise, and flat-fielding errors. We assume that the photon distribution function and the expected source photon count are known, that the profile is symmetric and sufficiently well sampled, and that the modeled noise contributions are uncorrelated. Under these assumptions, a first-order expansion of the estimating equations yields an analytical approximation to the variance of the positional estimate. We also provide a simpler approximation for Gaussian profiles.

These expressions allow the expected positional uncertainty to be evaluated without repeatedly generating and fitting noisy images. They provide a reference for assessing the performance attainable within the assumed measurement model and for identifying the noise sources that limit positional precision. We test the approximations using numerical experiments with Gaussian profiles and demonstrate their application to the performance evaluation of a hypothetical observing system.

This paper is organized as follows. \cref{sec:setup} defines the image and noise models and formulates the estimating equations. \cref{sec:ana} derives the variance approximation and examines its behavior in three limiting noise regimes. \cref{sec:experiment} compares the analytical predictions with numerical experiments. \cref{sec:discussion} discusses the scope of the approximations and demonstrates their application to system performance evaluation. \cref{sec:conclusion} summarizes the results.
\section{Setup}
\label{sec:setup}

In this section, we formulate the measurement of source positions. For simplicity, we assume that the photon distribution function on the focal plane (the point spread function) and the total photon count are known. We derive approximate estimating equations from weighted least-squares profile fitting. Details are described in the following sections.

\subsection{Photon distribution function}
\label{sec:setup:dist}

First, we define the photon distribution function $f(x,y \,|\, \mu_x, \mu_y, \sigma_x, \sigma_y)$. This function practically defines the point spread function or point response function.
\begin{equation}
f(x, y) ~\text{such that}~
f(x,y) \ge 0
~\text{and}~
\int f(x, y) \,\mathrm{d}x\,\mathrm{d}y = 1.
\end{equation}
The moments of the photon distribution function are defined as follows:
\begin{align}
& \iint f(x,y) x \, \mathrm{d}x \, \mathrm{d}y = \mu_{x},
\label{eq:pdf:integ:x} \\
& \iint f(x,y) y \, \mathrm{d}x \, \mathrm{d}y = \mu_{y},
\label{eq:pdf:integ:y} \\
& \iint f(x,y) (x - \mu_{x})^2 \, \mathrm{d}x \, \mathrm{d}y = \sigma_x^2,
\label{eq:pdf:integ:xx} \\
& \iint f(x,y) (y - \mu_{y})^2 \, \mathrm{d}x \, \mathrm{d}y = \sigma_y^2,
\label{eq:pdf:integ:yy}
\end{align}
where $\mu_x$ and $\mu_y$ are the locations of the source on the focal plane, and $\sigma_x$ and $\sigma_y$ define the sizes of the image along the $x$ and $y$ axes. We distinguish the model position $(\mu_x, \mu_y)$ from the true source position $(\mu_{x,0}, \mu_{y,0})$. We can safely assume that the photon distribution function has translational symmetry and the overall shape is scaled by $\sigma_x$ and $\sigma_y$. Thus, we assume that the photon distribution function can be represented in the following form.
\begin{equation}
f(x, y \,|\, \mu_x, \mu_y, \sigma_x, \sigma_y)
\propto f\left( \frac{x - \mu_x}{\sigma_x}, \frac{y - \mu_y}{\sigma_y} \right).
\end{equation}
In this paper, we use the former expression for clarity, and the scale parameters ($\sigma_x$ and $\sigma_y$) are omitted unless necessary.

We also define the discretized photon distribution function, or the point response function, given that the dimension of a pixel is $\Delta x \times \Delta y$.
\begin{equation}
\mathcal{F}(x, y) =
\int^{x + \Delta x/2}_{x - \Delta x/2} \mathrm{d}\xi
\int^{y + \Delta y/2}_{y - \Delta y/2} \mathrm{d}\eta
~ f(\xi, \eta \,|\, \mu_x, \mu_y).
\end{equation}
If the pixel area is sufficiently small, the discretized photon distribution function can be approximated as follows.
\begin{equation}
\mathcal{F}(x, y)
\simeq f(x, y) \Delta x \Delta y, \quad
\sum_{x, y} \mathcal{F}(x, y)
\simeq \int f(x, y) \,\mathrm{d}x\,\mathrm{d}y = 1.
\label{eq:pdf:discrete:normalize}
\end{equation}
Hereafter, the discretized photon distribution function is also called the photon distribution function. Using this approximation, we define the summation rules from \cref{eq:pdf:integ:x,eq:pdf:integ:y,eq:pdf:integ:xx,eq:pdf:integ:yy}.
\begin{align}
& \sum_{x,y} \mathcal{F}(x, y) x \simeq \mu_{x},
\\
& \sum_{x,y} \mathcal{F}(x, y) y \simeq \mu_{y},
\\
& \sum_{x,y} \mathcal{F}(x, y) (x - \mu_{x})^2 \simeq \sigma_x^2,
\\
& \sum_{x,y} \mathcal{F}(x, y) (y - \mu_{y})^2 \simeq \sigma_y^2.
\end{align}

\subsection{Expectation}
\label{sec:setup:ex}

We consider an ensemble of measurements with the same source profile, brightness, and noise parameters. To include flat-field uncertainty, this ensemble samples different detector locations or different realizations of the residual flat-field calibration errors. Images obtained at different detector locations are expressed in a common local coordinate system, with the true source position held fixed in these coordinates. We use angle brackets to denote the expectation of $X$ over this ensemble. For independently sampled measurements ${X_1, X_2, X_3, \ldots}$, their mean converges to $\langle X \rangle$. Photon-counting and detector noise fluctuate independently between measurements.

\subsection{Observables}
\label{sec:setup:obs}

Observables are the number of photons at $(x, y)$: $N_{x, y}$. Assuming that the total photon count is $N_0$, the expected number of photons from the source are described as
\begin{equation}
N_{x,y}^\text{src} = N_0 \mathcal{F}(x, y).
\end{equation}
We assume that the background light is appropriately removed using the adjacent sky level. Thus, $N_{x,y}$ is free from the residual offset and slope. However, the observables can be affected by noise. We introduce three types of noise sources.

The first one is the stochastic fluctuation of photon counts. The fluctuation in the number of photons is given by $\varepsilon_{x, y}$. Since photons follow Poisson statistics, $\varepsilon_{x, y}$ will fulfill the following characteristics.
\begin{equation}
\langle \varepsilon_{x,y} \rangle = 0,
\quad \langle \varepsilon_{x,y}^2 \rangle = N_0 \mathcal{F}(x, y).
\end{equation}

The second is uniform noise over the detector. The observables can be affected by background photons, dark current, and readout noise. Although the background current is successfully subtracted, its fluctuation remains in the observables. For simplicity, we assume that these noise sources are independent of the location $(x, y)$. The fluctuation due to uniform noise is denoted by $u_{x, y}$.
\begin{equation}
\langle u_{x,y} \rangle = 0,
\quad \langle u_{x,y}^2 \rangle = \delta^2,
\end{equation}
where $\delta^2$ is the variance of the uniform noise.

Detector pixels have different sensitivities. Such a sensitivity pattern is called an interpixel flat field. The sensitivity difference will be corrected in a calibration process called flat-fielding. However, the flat-fielding can be erroneous. The noise caused by flat-fielding errors $\phi_{x,y}$ has different statistical features.
\begin{equation}
\langle \phi_{x,y} \rangle = 0,
\quad \langle \phi_{x,y}^2 \rangle = \kappa^2 \big(N_0 \mathcal{F}(x, y)\big)^2,
\end{equation}
where $\kappa$ is a typical error in the flat-fielding. For a fixed detector location and calibration, the residual flat-field errors are fixed rather than redrawn in each exposure. In the ensemble defined in \cref{sec:setup:ex}, they vary between detector locations or calibration-error realizations and are therefore treated as random variables.

The background estimation is important in actual observations. An erroneous background estimation will affect the positional estimate. However, the impact of the background estimation errors can be sufficiently suppressed when the background level is estimated using a sufficient number of pixels. Although the impact of the background estimation errors should be quantitatively evaluated, we put it out of the scope of this paper.

\subsection{Least-squares Estimation}
\label{sec:setup:lse}

We start from weighted least-squares profile fitting to determine the positions of the sources. For the sake of simplicity, we assume that the total photon count $N_0$ and the exact shape of the photon distribution function are available. With the noise variances fixed at the true source position, the objective function is written as
\begin{align}
R^2 & =
\sum_{x,y} \frac{1}{s^2_{x,y}}
\Big( N_{x,y} - N_0 \mathcal{F}(x,y | \mu_x, \mu_y) \Big)^2
\\
& = \sum_{x,y} \frac{1}{s^2_{x,y}}
\Big[
N_{x,y}^2 - 2N_0N_{x, y}\mathcal{F}(x,y | \mu_x, \mu_y)
+ N_0^2 \mathcal{F}(x,y | \mu_x, \mu_y)^2
\Big], \\
s_{x,y}^2
& = \kappa^2 \big(N_0\mathcal{F}\left(x, y | \mu_{x,0}, \mu_{y,0} \right)\big)^2
+ N_0\mathcal{F}\left(x, y | \mu_{x,0}, \mu_{y,0} \right)
+ \delta^2,
\end{align}
where $s_{x,y}$ is the total uncertainty of $N_{x, y}$. The uncertainty is composed of three components.

The derivative of $R^2$ with respect to $\mu_x$ retains the full residual:
\begin{equation}
\frac{\partial R^2}{\partial \mu_x}
= -2 N_0 \sum_{x,y}
\frac{N_{x,y} - N_0\mathcal{F}(x, y | \mu_x, \mu_y)}{s_{x,y}^2}
\frac{\partial \mathcal{F}}{\partial \mu_x}(x, y | \mu_x, \mu_y).
\end{equation}
Since the true position is unknown, we define a model variance evaluated at the trial position:
\begin{equation}
v_{x,y}(\mu_x, \mu_y)
= \kappa^2 \big(N_0\mathcal{F}(x, y | \mu_x, \mu_y)\big)^2
+ N_0\mathcal{F}(x, y | \mu_x, \mu_y)
+ \delta^2.
\end{equation}
Thus, $s_{x,y}^2 = v_{x,y}(\mu_{x,0}, \mu_{y,0})$. We consider a joint expansion in the noise fluctuations and the displacement from the true position. Both the residual and the change in inverse variance, $1/v_{x,y}(\mu_x, \mu_y) - 1/s_{x,y}^2$, vanish at the noise-free true position and are first-order quantities. Their product is therefore second order. Replacing $s_{x,y}^2$ by $v_{x,y}(\mu_x, \mu_y)$ in the stationary condition preserves that condition through first order, giving the approximate estimating equation
\begin{equation}
\sum_{x,y}
\frac{N_{x,y} - N_0\mathcal{F}(x, y | \mu_x, \mu_y)}{v_{x,y}(\mu_x, \mu_y)}
\frac{\partial \mathcal{F}}{\partial \mu_x}(x, y | \mu_x, \mu_y)
= 0.
\end{equation}
Here, the variance is substituted into the stationary condition rather than differentiated as part of a new objective function.

We assume that the profile is smooth and reflection-symmetric about $x = \mu_x$ and $y = \mu_y$. We introduce a derivative factor, $\hat{\mathcal{F}}_x$, by factoring the displacement $x - \mu_x$ out of the derivative of the photon distribution function.
\begin{equation}
\frac{\partial \mathcal{F}}{\partial \mu_x}(x, y | \mu_x, \mu_y)
= (x - \mu_x) \hat{\mathcal{F}}_x(x, y | \mu_x, \mu_y).
\label{eq:lse:derivative_factor}
\end{equation}
The profile $\mathcal{F}$, the derivative factor $\hat{\mathcal{F}}_x$, and the model variance $v_{x,y}$ are even functions of $x - \mu_x$, whereas $\partial\mathcal{F}/\partial\mu_x$ is odd. For sufficiently fine pixel sampling and a summation region large enough that boundary effects are negligible, the sum can be replaced by an integral. The model contribution to the estimating equation then vanishes by symmetry within this approximation:
\begin{equation}
\sum_{x,y}
\frac{N_0\mathcal{F}(x, y | \mu_x, \mu_y)}{v_{x,y}(\mu_x, \mu_y)}
\frac{\partial \mathcal{F}}{\partial \mu_x}(x, y | \mu_x, \mu_y)
\simeq 0.
\end{equation}

Using \cref{eq:lse:derivative_factor}, we define
\begin{equation}
\Psi_x(x, y \,|\, \mu_x, \mu_y) = \frac{
\displaystyle
N_0\hat{\mathcal{F}}_x\left(x, y | \mu_{x}, \mu_{y} \right)
}{
\displaystyle
v_{x,y}(\mu_x, \mu_y)
}.
\end{equation}
The function $\Psi_y$ is defined in the same way. Under the approximations above, the estimating equations take the form $Z_x = 0$ and $Z_y = 0$, where
\begin{align}
Z_x(\mu_x, \mu_y)
& = \sum_{x,y} N_{x, y} \Psi_{x}(x, y \,|\, \mu_{x}, \mu_{y}) (x - \mu_{x}),
\label{eq:lse:zx} \\
Z_y(\mu_x, \mu_y)
& = \sum_{x,y} N_{x, y} \Psi_{y}(x, y \,|\, \mu_{x}, \mu_{y}) (y - \mu_{y}).
\label{eq:lse:zy}
\end{align}
Hereafter, we call $Z_x(\mu_x, \mu_y)$ and $Z_y(\mu_x, \mu_y)$ the estimating functions. The positional estimates are obtained by solving the corresponding estimating equations. We consider the local solution near the true source position, assuming that the Jacobian of the estimating functions is nonsingular there. Within the fine-sampling and negligible-boundary approximations, this solution agrees with the fixed-weight least-squares solution to first order in the noise fluctuations and position errors.

For a nonzero denominator, the estimate $\hat\mu_x$ can be written in the following form.
\begin{equation}
Z_x(\hat\mu_x, \hat\mu_y)= 0
\iff
\hat\mu_{x} = \frac{
\displaystyle \sum_{x, y} N_{x, y} \Psi_x(x, y | \hat\mu_x, \hat\mu_y) x
}{
\displaystyle \sum_{x, y} N_{x, y} \Psi_x(x, y | \hat\mu_x, \hat\mu_y)
}.
\label{eq:lse:optimal}
\end{equation}
The equation shows that the estimate is the centroid of the data $N_{x, y}$ weighted by $\Psi_x(x, y)$. We therefore call $\Psi_x(x, y)$ and $\Psi_y(x, y)$ weight functions. The shape of the weight function $\Psi_x(x, y)$ matters in the accuracy of the positional measurement.

\section{Analysis}
\label{sec:ana}

\subsection{Shape of the weight function}
\label{sec:ana:weight}

We illustrate the shapes of the weight function in different cases. Here, we focus on the profile of the weight function at $y = \mu_{y}$. To simplify the problem further, we assume that the photon distribution function is given by a Gaussian function.
\begin{equation}
\mathcal{F}(x, y | \mu_x, \mu_y)
= \frac{1}{2\pi\sigma_x\sigma_y}
\exp\left(-\frac{1}{2}\frac{(x - \mu_x)^2}{\sigma_x^2}\right)
\exp\left(-\frac{1}{2}\frac{(y - \mu_y)^2}{\sigma_y^2}\right).
\end{equation}
In the case that the photon distribution function is given by a Gaussian function, the derivative factor is also provided by a Gaussian function with the same width.
\begin{equation}
\therefore~
\hat{\mathcal{F}}_x(x, y | \mu_x, \mu_y)
= \frac{1}{\sigma^2_x} \mathcal{F}(x, y | \mu_x, \mu_y).
\end{equation}
For a Gaussian profile, the derivative factor peaks at the source position. The general variance formula derived below also applies to smooth, reflection-symmetric non-Gaussian profiles under the stated assumptions.

\begin{table}[t]
\centering
\caption{Parameters for weight functions}
\label{tab:weight:params}
\begin{tabular}{cll}
\toprule
\multicolumn{1}{c}{Parameter}
& \multicolumn{1}{c}{Value}
& \multicolumn{1}{c}{Comment} \\
\midrule
$\sigma_x$
& \qty{1.5}{pix}
& the width of the PSF along the $x$ axis \\
$\sigma_y$
& \qty{1.5}{pix}
& the width of the PSF along the $y$ axis \\
$N_0$
& \num{e4}, \num{e5}, \num{e6}, \num{e7}
& the total photon count \\
$\kappa$
& \qty{0.3}{\percent}
& the uncertainties of flat fielding \\
$\delta$
& \qty{50}{\electron}
& the total uniform noise \\
\bottomrule
\end{tabular}
\end{table}

\begin{figure}[tp]
\centering
\includegraphics[width=0.9\linewidth]{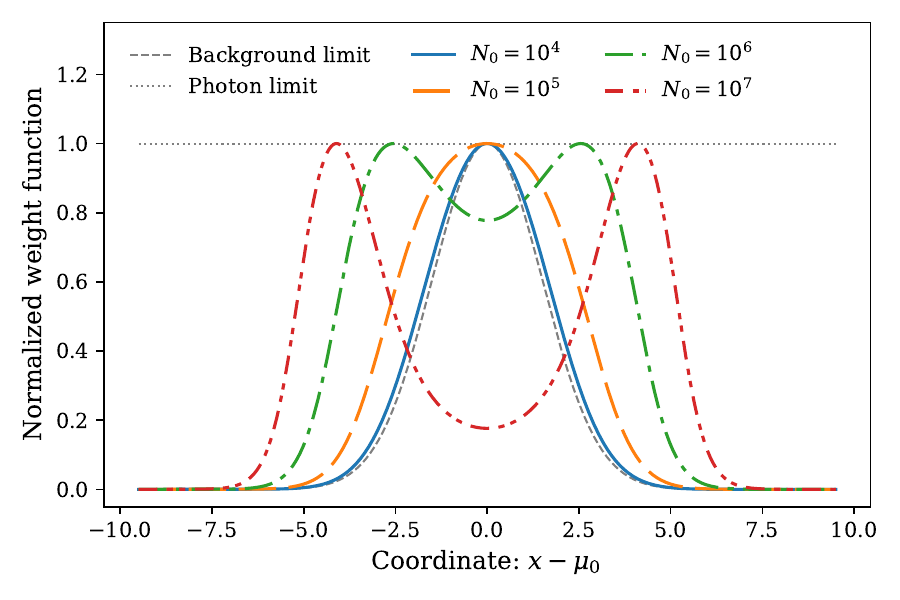}
\caption{
Normalized shapes of the weight functions with different photon counts. For reference, the background-noise limited and photon-noise limited cases are illustrated in the dashed and dotted lines, respectively.
// \textbf{ALT text:} Symmetric weight profiles change from a central peak to a broad plateau and then two separated peaks as photon counts increase. The central weight decreases while the peaks move farther from the source.
}
\label{fig:weight:shape}
\end{figure}

The profile of the weight function at $y = \mu_{y}$ is described below.
\begin{equation}
\Psi_x(x)= \Psi_x(x, \mu_{y, 0})
= \frac{
N_0 \mathcal{F}(x, \mu_{y, 0}) / \sigma_x^{2}
}{
\kappa^2 \big(N_0\mathcal{F}(x, \mu_{y, 0})\big)^2
+ N_0\mathcal{F}(x, \mu_{y, 0})
+ \delta^2
}.
\end{equation}
We illustrate the normalized shape of the weight function using the parameters listed in \cref{tab:weight:params}. The normalized weight functions are illustrated in \cref{fig:weight:shape}. For reference, we also show the weight functions for the background-noise limited and photon-noise limited cases in the gray dashed and dotted lines.

When the uncertainty is dominated by the source photon noise, the weight function becomes constant. In this case, the estimate (\cref{eq:lse:optimal}) is reduced to the simple centroid. Notably, the same solution is derived when we treat $N_{x,y}/N_0$ as the empirical distribution and minimize the Kullback-Leibler divergence, where we implicitly assume that the data follow Poisson statistics. On the other hand, when the uniform background noise dominates the uncertainty, the weight function has the same shape as the derivative factor, and the data around the peak are strongly weighted.

The solid lines show the weight functions for different stellar brightnesses. When the photon count is small (${\sim}\num{e4}$), the weight function is similar to the background-noise-limited case. As the photon count increases (${\sim}\num{e5}$), the central part of the weight function becomes flat since this region becomes photon-noise-limited. When the photon count increases further (${\gtrsim}\num{e6}$), the outskirts are more heavily weighted since the central part is dominated by flat-fielding errors. With even more photon counts, regions even farther out are up-weighted.

\subsection{Uncertainty analysis}
\label{sec:ana:uncertainty}

We evaluate the first-order statistical properties of the positional estimates defined in \cref{sec:setup:lse}. These estimates are locally equivalent to the fixed-weight least-squares solution at the order retained here and satisfy the estimating equations (\cref{eq:lse:zx,eq:lse:zy}).
\begin{equation}
Z_x(\hat\mu_x, \hat\mu_y) = 0, \quad Z_y(\hat\mu_x, \hat\mu_y) = 0.
\end{equation}
Note that these functions also contain the random variables, $\varepsilon_{x, y}$, $u_{x,y}$, and $\phi_{x, y}$. First, we evaluate the expectation of $Z_x(\mu_{x,0}, \mu_{y,0})$.
\begin{align}
\left\langle Z_x(\mu_{x, 0}, \mu_{y, 0}) \right\rangle
& = \left\langle
\sum_{x,y} N_{x, y} \Psi_x(x, y \,|\, \mu_{x, 0}, \mu_{y, 0})(x - \mu_{x, 0})
\right\rangle
\\
& = N_0 \sum_{x,y} \mathcal{F}(x,y) \Psi_x(x, y \,|\, \mu_{x, 0}, \mu_{y, 0}) (x - \mu_{x, 0}).
\end{align}
$\mathcal{F}(x, y)$ and $\Psi_x(x, y)$ are expected to be even functions with respect to $x - \mu_{x, 0}$. Thus, the function in the summation is an odd function with respect to $x - \mu_{x, 0}$. As long as the summation area is sufficiently large, the expectation of $Z_x(\mu_{x,0}, \mu_{y,0})$ is supposed to be zero.

Then, we evaluate the partial derivatives of $Z_x(\mu_x, \mu_y)$ at $\mu_x = \mu_{x, 0}$, $\mu_y = \mu_{y, 0}$, $\varepsilon_{x, y} = 0$, $u_{x, y} = 0$, and $\phi_{x, y} = 0$. Hereafter, we use $\mathcal{P}$ to denote the evaluation point. The first-order derivatives are calculated below.
\begin{align}
\frac{\partial Z_x}{\partial \mu_x}\Bigg|_{\mathcal{P}}
& = \sum_{x, y} N_0\mathcal{F}(x, y) \, \left[
(x - \mu_{x, 0})\,\frac{\partial\Psi_x}{\partial\mu_x}(x, y \,|\, \mu_{x, 0}, \mu_{y, 0})
- \Psi_x(x, y \,|\, \mu_{x, 0}, \mu_{y, 0}) \right].
\\
\frac{\partial Z_x}{\partial \varepsilon_{x, y}}\Bigg|_{\mathcal{P}}
& = \frac{\partial Z_x}{\partial u_{x, y}}\Bigg|_{\mathcal{P}}
= \frac{\partial Z_x}{\partial \phi_{x, y}}\Bigg|_{\mathcal{P}}
= \Psi_x(x, y \,|\, \mu_{x, 0}, \mu_{y, 0}) (x - \mu_{x, 0}).
\end{align}
We assume that the expression inside the sum for the partial derivative of $Z_x$ with respect to $\mu_y$ is odd in $x - \mu_{x,0}$. Its sum therefore vanishes over a symmetric summation region, so this partial derivative is zero at $\mathcal{P}$. We expand $Z_x(\mu_x, \mu_y)$ around the $\mathcal{P}$ point as a function of $\mu_x$, $\mu_y$, $\varepsilon_{x, y}$, $u_{x, y}$, and $\phi_{x, y}$.
\begin{equation}
Z_x(\mu_x, \mu_y) \simeq
\frac{\partial Z_x}{\partial \mu_x}\Bigg|_\mathcal{P} (\mu_x - \mu_{x, 0})
+ \sum_{x, y} \left(
\frac{\partial Z_x}{\partial \varepsilon_{x, y}}\Bigg|_\mathcal{P} \varepsilon_{x, y}
+ \frac{\partial Z_x}{\partial u_{x, y}}\Bigg|_\mathcal{P} u_{x, y}
+ \frac{\partial Z_x}{\partial \phi_{x, y}}\Bigg|_\mathcal{P} \phi_{x, y}
\right).
\label{eq:ana:zx:expand}
\end{equation}
We substitute $\mu_x$ and $\mu_y$ with $\hat\mu_x$ and $\hat\mu_y$, and \cref{eq:ana:zx:expand} equals to zero. Then, we solve the equation with respect to $\hat\mu_x$.
\begin{align}
\hat\mu_x & \simeq \mu_{x, 0}
- \frac{\displaystyle
\sum_{x, y}
\Psi_x(x, y)(x - \mu_{x, 0})
\Big[~
\varepsilon_{x, y} + u_{x, y} + \phi_{x, y}
~\Big]
}{\displaystyle
N_0\sum_{x,y}\mathcal{F}(x,y)\left[
(x - \mu_{x, 0}) \frac{\partial\Psi_x}{\partial\mu_x}(x,y) - \Psi_x(x,y)
\right]}.
\label{eq:ana:mux:approx}
\end{align}
It is obvious that the expectation of $\hat\mu_x$ is $\mu_{x, 0}$. As long as the higher order terms are negligible, the best estimate $\hat\mu_x$ is an unbiased estimate of $\mu_{x, 0}$.

Since we assume that the noise elements are not correlated with each other, the variance of $\hat\mu_x$ is easily estimated from \cref{eq:ana:mux:approx}.
\begin{align}
\text{Var}(\hat\mu_x) & \simeq
\frac{\displaystyle
\sum_{x, y}
\Psi_x(x, y)^2(x - \mu_{x, 0})^2
~ \Big(
\kappa^2 N_0^2 \mathcal{F}(x, y)^2
+ N_0 \mathcal{F}(x, y)
+ \delta^2
\Big)
}{\displaystyle
\left[ N_0\sum_{x,y}\mathcal{F}(x,y)\left[
\Psi_x(x,y) - (x - \mu_{x, 0}) \frac{\partial\Psi_x}{\partial\mu_x}(x,y)
\right] \right]^2}.
\label{eq:ana:mux:var0}
\end{align}
Note that \cref{eq:ana:mux:var0} can be used for arbitrary choices of the weight function. When the weight function is based on the appropriate noise model, \cref{eq:ana:mux:var0} can be reduced below.
\begin{equation}
\text{Var}(\hat\mu_x) \simeq
\frac{\displaystyle
\sum_{x, y}
N_0 \hat{\mathcal{F}}_x(x, y)\Psi_x(x, y)(x - \mu_{x, 0})^2
}{\displaystyle
\left[ N_0\sum_{x,y}\mathcal{F}(x,y)\left[
\Psi_x(x,y) - (x - \mu_{x, 0}) \frac{\partial\Psi_x}{\partial\mu_x}(x,y)
\right] \right]^2}.
\label{eq:ana:mux:variance}
\end{equation}
Approximating the sum in the denominator of \cref{eq:ana:mux:variance} by an integral and integrating by parts while neglecting boundary terms, we obtain the following simplified expression. The inverse variance is given by the sum over pixels of the squared positional sensitivity divided by the noise variance.
\begin{equation}
\text{Var}(\hat\mu_x) \simeq
\left[
\sum_{x, y}
N_0 \hat{\mathcal{F}}_x(x, y)\Psi_x(x, y)(x - \mu_{x, 0})^2
\right]^{-1}
=~~
\left[
N_0^2
\sum_{x,y}
\frac{1}{s_{x, y}^2}
\left(\dfrac{\partial \mathcal{F}(x,y)}{\partial \mu_x}\right)^2
\right]^{-1}.
\label{eq:ana:mux:variance:reduced}
\end{equation}
Thus, we can analytically estimate the variance of the least-squares estimate $\hat\mu_x$ when we have the photon distribution function $\mathcal{F}(x, y)$, the total photon count $N_0$, the background noise level $\delta$, and the flat-fielding uncertainty $\kappa$.

\begin{figure}[tp]
\centering
\includegraphics[width=0.9\linewidth]{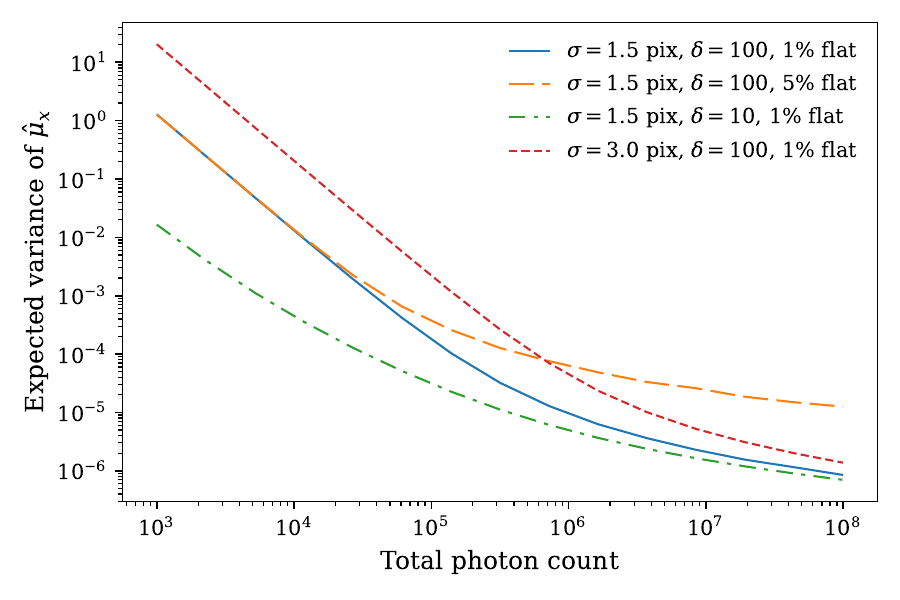}
\caption{
Expected variances of $\hat\mu_x$ with different parameters, where the photon distribution function is assumed to be the Gaussian function. Colors and line styles distinguish the parameter sets.
// \textbf{ALT text:} Positional variance decreases with increasing photon count, becoming progressively shallower. Greater background noise raises variance mainly at low counts, stronger flat-fielding errors raise it mainly at high counts, and broader profiles increase it.
}
\label{fig:ana:variance:curve}
\end{figure}

\Cref{fig:ana:variance:curve} shows the positional variances predicted by \cref{eq:ana:mux:variance:reduced} for four parameter sets, assuming a Gaussian photon distribution. The reference case is $(\sigma, \kappa, \delta) = (\qty{1.5}{pix}, \qty{1}{\percent}, \qty{100}{\electron})$. The other curves show the effects of increasing $\kappa$ to \qty{5}{\percent}, reducing $\delta$ to \qty{10}{\electron}, or increasing $\sigma$ to \qty{3.0}{pix}, with the remaining parameters held fixed. The same parameter sets are used for the numerical validation in \cref{sec:experiment:validation}.

The variance decreases with increasing photon count, while the slope becomes shallower at high photon counts. The steeply declining regime at low photon counts is the background-noise-limited regime; increasing $\delta$ raises the variance mainly in this regime. Conversely, the slowly declining regime at high photon counts is the flat-fielding-error-limited regime, where the variance is particularly sensitive to $\kappa$. An intermediate photon-noise-limited regime appears when the background noise and flat-fielding errors are sufficiently small. Among these four cases, this regime is apparent only for $\delta = \qty{10}{\electron}$, where the reduced background allows source photon noise to dominate before flat-fielding errors become important. Increasing $\sigma$ broadens the source profile and increases the positional variance. The relative contributions of the three noise components, together with the source width, determine the shape and level of each variance curve.

\subsection{Approximation}
\label{sec:ana:approx}

We derive a more human-friendly formula for a better understanding of \cref{eq:ana:mux:variance:reduced}. The variance of $\hat\mu_x$ is approximated in three extreme cases: the background-noise limited case, the photon-noise limited case, and the flat-fielding error limited case. For the sake of simplicity, we assume the Gaussian photon distribution function.

\subsubsection{Background-noise limited case}
\label{sec:ana:approx:background}

First, we provide the background-noise limited case, where a source is faint, and the uniform background noise is the main contributor. The weight function is approximated to be proportional to the original photon-distribution function.
\begin{equation}
\Psi_x(x, y) = \frac{
N_0\mathcal{F}(x,y) / \sigma_x^2
}{
\kappa^2 \big(N_0\mathcal{F}(x, y)\big)^2
+ N_0\mathcal{F}(x, y)
+ \delta^2
} ~~\rightarrow~~
\frac{N_0}{\delta^2 \sigma_x^2}\mathcal{F}(x, y)
\end{equation}
The inverse variance, given by the first sum in \cref{eq:ana:mux:variance:reduced}, is calculated as follows.
\begin{equation}
N_0 \sum_{x, y} \frac{\mathcal{F}(x, y)}{\sigma_x^2} \Psi_x(x, y) (x - \mu_{x, 0})^2
\simeq \frac{N_0^2}{\delta^2\sigma_x^4} \sum_{x, y} \mathcal{F}(x, y)^2 (x - \mu_{x, 0})^2
\simeq \frac{N_0^2}{8\pi \delta^2 \sigma_x^3 \sigma_y}
\end{equation}
Finally, the variance in the background-noise limited case is obtained as follows.
\begin{equation}
\text{Var}(\hat{\mu}_x)
\simeq 8\pi \frac{\delta^2}{N_0^2}\sigma_x^3\sigma_y
\label{eq:ana:approx:background:var}
\end{equation}
In this case, the variance rapidly decreases with $N_0^{-2}$ in high photon counts since the strength of the noise is independent of $N_0$. The variance corresponds to the second moment of $u_{x, y}$ calculated over the size of the photon distribution function $\sim \sigma_x{\times}\sigma_y$. Consequently, this term depends on $\sigma_x^3\sigma_y$, and the width of the point spread function greatly impacts this term.

\subsubsection{Photon-noise limited case}
\label{sec:ana:approx:photon}

When the photon noise is not negligible, the weight function is reduced to the following form.
\begin{equation}
\Psi_x(x, y) = \frac{
N_0\mathcal{F}(x, y) / \sigma_x^2
}{
\kappa^2 \big(N_0\mathcal{F}(x, y)\big)^2
+ N_0\mathcal{F}(x, y)
+ \delta^2
} ~~\rightarrow~~
\frac{1}{\sigma_x^2}
\frac{
N_0\mathcal{F}(x, y)
}{
N_0\mathcal{F}(x, y) + \delta^2
}.
\end{equation}
The weight function is almost constant within a specific region and goes to zero otherwise. Thus, we approximate the weight function as follows.
\begin{equation}
\Psi_x(x, y) \simeq \begin{cases}
~ 1/\sigma_x^2 & \text{for } \displaystyle r^2 \le r_0^2 \quad \text{(Region A)} \\
~ 0 & \text{for } \displaystyle r^2 > r_0^2
\end{cases}.
\end{equation}
\begin{equation}
r^2 = \left(\frac{x - \mu_{x,0}}{\sigma_x}\right)^2 + \left(\frac{y - \mu_{y,0}}{\sigma_y}\right)^2, \quad
r_0^2 = 2 \log\frac{N_0}{2\pi \sigma_x \sigma_y \delta^2}.
\end{equation}
In the photon-noise limited case, we safely assume that $N_0 \gg \delta^2 \sigma_x \sigma_y$. Thus, the photon-distribution function is well contained in the summation region. The inverse variance is easily calculated below.
\begin{equation}
N_0 \sum_{x, y} \frac{\mathcal{F}(x, y)}{\sigma_x^2} \Psi_x(x, y) (x - \mu_{x, 0})^2
\simeq \frac{N_0}{\sigma_x^4} \sum_{A} \mathcal{F}(x, y) (x - \mu_{x, 0})^2
\simeq \frac{N_0}{\sigma_x^2}.
\end{equation}
Then, the variance in the photon-noise limited case is provided below.
\begin{equation}
\text{Var}(\hat{\mu}_x) \simeq \frac{\sigma_x^2}{N_0}
\label{eq:approx:photon:var}
\end{equation}
This result is equivalent to the statistics of the simple centroid considering only the stellar signals. Each photon is distributed with variance $\sigma_x^2$. Thus, the variance of the centroid is $\sigma_x^2/N_0$.

\subsubsection{Flat-fielding error limited case}
\label{sec:ana:approx:flat}

When the photon count increases more, the uncertainty is dominated by the flat-fielding errors. The weight function is approximated by the following form.
\begin{equation}
\Psi_x(x, y) = \frac{
N_0\mathcal{F}(x, y)/\sigma_x^2
}{
\kappa^2 \big(N_0\mathcal{F}(x, y)\big)^2
+ N_0\mathcal{F}(x, y)
+ \delta^2
} ~~\rightarrow~~
\frac{1}{\sigma_x^2}
\frac{
N_0\mathcal{F}(x, y)
}{
\kappa^2 \Big(N_0\mathcal{F}(x, y)\Big)^2
+ N_0\mathcal{F}(x, y)
}
\end{equation}
As illustrated in \cref{sec:ana:weight}, the weight function has a hole at the center at high photon counts. Thus, we further approximate the product of the photon distribution function and the weight function as follows.
\begin{equation}
N_0\mathcal{F}(x, y)\Psi_x(x, y) \simeq \begin{cases}
~ \kappa^{-2}\sigma_x^{-2} & \text{for } r^2 \le r_0^2 \quad\text{(Region B)} \\
~ 0 & \text{for } r^2 > r_0^2
\end{cases}
\end{equation}
\begin{equation}
r^2 = \left(\frac{x - \mu_{x,0}}{\sigma_x}\right)^2 + \left(\frac{y - \mu_{y,0}}{\sigma_y}\right)^2, \quad
r_0^2 = 2 \log\frac{\kappa^2 N_0}{2\pi \sigma_x \sigma_y}
\end{equation}
The inverse variance is calculated as follows.
\begin{equation}
N_0 \sum_{x, y} \frac{\mathcal{F}(x, y)}{\sigma_x^2} \Psi_x(x, y) (x - \mu_{x, 0})^2
\simeq
\frac{1}{\kappa^2\sigma_x^4} \sum_{B} (x - \mu_{x, 0})^2
\simeq
\frac{\pi}{4}
\frac{1}{\kappa^2}\frac{\sigma_y}{\sigma_x} r_0^4
\end{equation}
Then, the variance in the flat-fielding error limited case is described below.
\begin{equation}
\text{Var}(\hat{\mu}_x) \simeq
\frac{1}{\pi} \kappa^2 \frac{\sigma_x}{\sigma_y}
\left[\log\left(
\frac{\kappa^2 N_0}{2\pi \sigma_x \sigma_y}
+ \Delta
\right)\right]^{-2},
\label{eq:approx:flat:var}
\end{equation}
Here, we introduce a constant $\Delta$ to suppress the divergence in low photon count conditions. We tentatively set $\Delta = 20$ in this paper, corresponding to $r_0^2 \approx 6$ in low photon conditions.

The variance weakly depends on $N_0$. As shown in \cref{fig:weight:shape}, the data in the outer region is strongly weighted with increasing $N_0$ in the flat-fielding error limited case. Consequently, the flat-fielding errors are diluted in the virtually extended evaluation area ($\sim \pi r_0^2$).

\subsubsection{Combined approximation}
\label{sec:ana:approx:combined}

\begin{figure}[tp]
\centering
\includegraphics[width=0.9\linewidth]{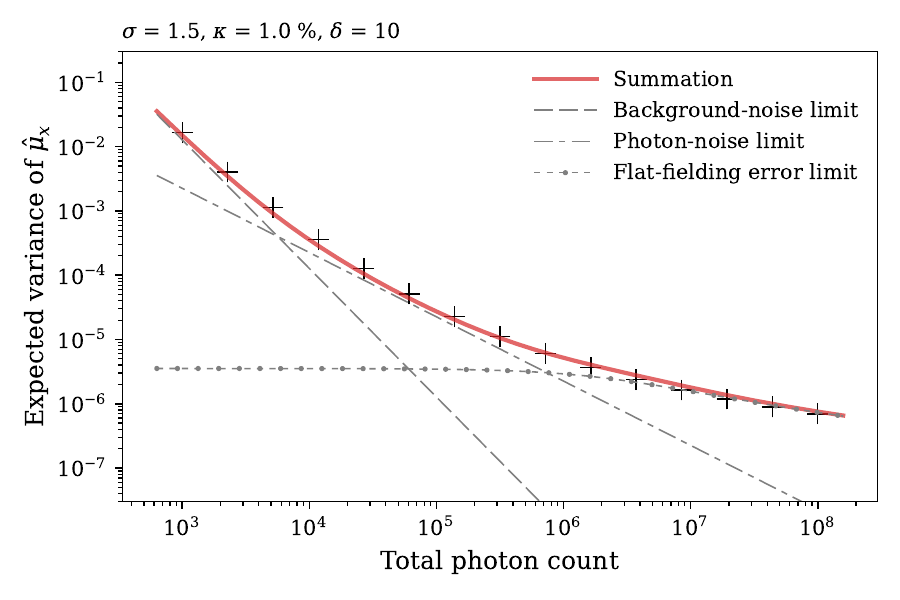}
\caption{
Approximation of the variance curve. The red solid line shows the approximation by \cref{eq:ana:approx:total}. The black plus symbols show the variance curve directly evaluated from \cref{eq:ana:mux:variance:reduced}. The gray curves show the background-noise limit (long dashes), photon-noise limit (alternating long and short dashes), and flat-fielding-error limit (short dashes with circular markers).
// \textbf{ALT text:} The combined approximation closely follows the directly calculated variance across the plotted photon counts. Background noise, photon noise, and flat-fielding errors successively dominate as photon counts increase, producing progressively shallower slopes.
}
\label{fig:ana:approx}
\end{figure}

Combining the above extreme cases (\cref{eq:ana:approx:background:var,eq:approx:photon:var,eq:approx:flat:var}), we approximate the variance of $\hat\mu_x$.
\begin{equation}
\text{Var}(\hat{\mu}_x) \approx
\frac{1}{\pi} \kappa^2 \frac{\sigma_x}{\sigma_y}
\left[\log\left(\frac{\kappa^2 N_0}{2\pi \sigma_x \sigma_y} + \Delta\right)\right]^{-2}
+~ \frac{\sigma_x^2}{N_0}
~+~ 8\pi \frac{\delta^2}{N_0^2} \sigma_x^3\sigma_y
\label{eq:ana:approx:total}
\end{equation}
\cref{fig:ana:approx} illustrates the expected noise characteristics of the three cases. The photon distribution function is given by a Gaussian function with $\sigma_x = \sigma_y = 1.5$, $\kappa = \qty{1}{\percent}$, and $\delta = \qty{10}{\electron}$. The black plus symbols show the variance curve directly evaluated from \cref{eq:ana:mux:variance:reduced}. The red solid line is calculated by \cref{eq:ana:approx:total}. For reference, the contributions from the background-limited, photon-noise-limited, and flat-fielding-error-limited cases are shown by the gray curves with long dashes, alternating long and short dashes, and short dashes with circular markers, respectively. The red line traces the plus symbols well. The fractional deviation from the direct method is about \qty{10}{\percent} in standard deviation. Thus, we conclude that \cref{eq:ana:approx:total} can provide a good estimate of the uncertainty.

\section{Experiments}
\label{sec:experiment}

\subsection{Data generation and position-error estimation}
\label{sec:experiment:procedure}

We evaluated positional uncertainties using Monte Carlo experiments with Gaussian source profiles. Each image consisted of $21 \times 21$ pixels with pixel-center coordinates $x,y \in \{-10,-9,\ldots,9,10\}$. For each parameter set and input photon count $N_0 \in \{\num{e4}, \num{e5}, \num{e6}, \num{e7}\}$, we generated \num{1000} independent realizations. The true source coordinates were independently drawn from uniform distributions over the central pixel, $[-0.5,0.5]$ in each coordinate.

We evaluated the Gaussian profile at the pixel centers and drew Poisson photon counts with means $N_0\mathcal{F}(x,y | \mu_{x,0},\mu_{y,0})$. These counts were multiplied by Gaussian flat-field factors with mean unity and standard deviation $\kappa$, and independent Gaussian background noise with mean zero and standard deviation $\delta$ was added. All random fluctuations were sampled independently between pixels and realizations. In particular, the flat-field factors were redrawn for each realization, consistently with the ensemble described in \cref{sec:setup:ex}.

For the profile-fitting estimators, we numerically minimized the full least-squares objective $R^2$ introduced in \cref{sec:setup:lse}, retaining the complete model residual without the approximations used to derive the estimating equations. The photon count $N_0$ and both positional coordinates were optimized jointly, with the fitted photon count constrained to be non-negative and the Gaussian width held fixed. For the noise-weighted fit, the per-pixel variances were evaluated from the input photon count, true source position, and adopted noise model, and held fixed throughout the minimization. The fitted photon count was therefore allowed to vary without changing the weights. The fits were initialized at the image center, with the photon count set to the sum of the positive pixel values.

We calculated the positional errors relative to the true source position of each realization. The variances shown below are the empirical variances of $\hat\mu_x-\mu_{x,0}$ over the \num{1000} realizations. Photon counts on the horizontal axes refer to the input values, rather than the fitted counts.

\subsection{Comparison of positional estimators}
\label{sec:experiment:comparison}

\begin{figure}[p]
\centering
\includegraphics[width=0.9\linewidth]{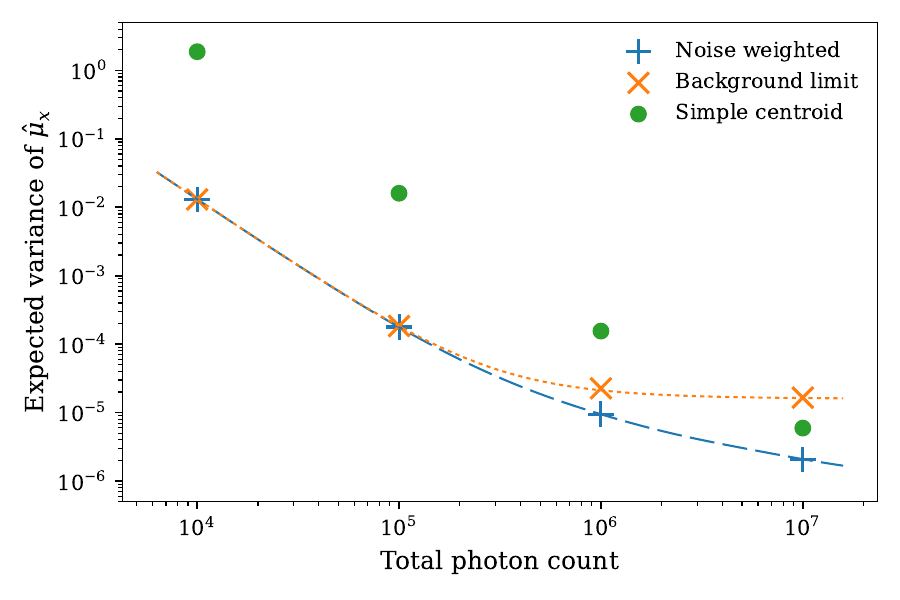}
\caption{
Comparison with numerical experiments. The blue plus symbols, orange crosses, and green circles show the variances of the noise-weighted, background-limited, and simple centroid estimates, respectively, as functions of the total photon count $N_0$. The blue dashed and orange dotted curves show the analytical approximations for the noise-weighted and background-limited estimates, respectively.
// \textbf{ALT text:} Logarithmic plot of positional variance versus photon count. Noise-weighted and background-limited estimates perform similarly at low counts. At high counts, background-limited variance levels off while noise-weighted variance continues decreasing. The simple centroid has the largest variance at low counts but outperforms the background-limited estimate at the highest count.
}
\label{fig:experiment:comparison}
\end{figure}

We compared three estimators using $(\sigma, \kappa, \delta) = (\qty{1.5}{pix}, \qty{1}{\percent}, \qty{100}{\electron})$:

\begin{enumerate}
\item The noise-weighted least-squares estimate. The full objective $R^2$ was minimized using the fixed inverse-variance weights described in \cref{sec:experiment:procedure}.
\item The background-limited estimate. The same profile-fitting objective was minimized with effectively uniform least-squares weights, corresponding to the limit in which background noise dominates the adopted noise model.
\item The simple centroid. The first moment of the data was calculated without any weights or profile fitting.
\end{enumerate}
The results are illustrated in \cref{fig:experiment:comparison}. The blue plus symbols, orange crosses, and green circles show the variances of the noise-weighted, background-limited, and simple centroid estimates, respectively.

At the two lowest photon counts, the simple centroid has the largest variance because it includes noise from the entire image, while the noise-weighted and background-limited estimates have similar variances. At higher photon counts, the noise-weighted estimate achieves the smallest variance. The background-limited fit does not account for the increased flat-fielding variance in the bright source core and is therefore more sensitive to flat-fielding errors. Its variance approaches a floor, and at $N_0 = \num{e7}$ the simple centroid also outperforms it.

The blue dashed and orange dotted curves in \cref{fig:experiment:comparison} are the approximations calculated using \cref{eq:ana:mux:var0} for the noise-weighted and background-limited estimates, respectively. The analytical curves reproduce the measured variances in both cases. Although the analytical derivation treats $N_0$ as known, it is optimized jointly with position in these experiments. In a first-order expansion around the true solution, profile symmetry eliminates the coupling between photon-count and positional errors. The proposed variance approximations therefore remain applicable when $N_0$ is fitted simultaneously.

\subsection{Validation of variance predictions}
\label{sec:experiment:validation}

We investigated the validity of \cref{eq:ana:mux:variance:reduced} for the four parameter sets shown in \cref{fig:ana:variance:curve}, using the procedure described in \cref{sec:experiment:procedure}. We used $(\sigma, \kappa, \delta) = (\qty{1.5}{pix}, \qty{1}{\percent}, \qty{100}{\electron})$ as the reference case. The other three cases changed one parameter at a time to $\kappa = \qty{5}{\percent}$, $\delta = \qty{10}{\electron}$, or $\sigma = \qty{3.0}{pix}$, with the remaining parameters held at their reference values.

\begin{figure}[tp]
\centering
\includegraphics[width=0.9\linewidth]{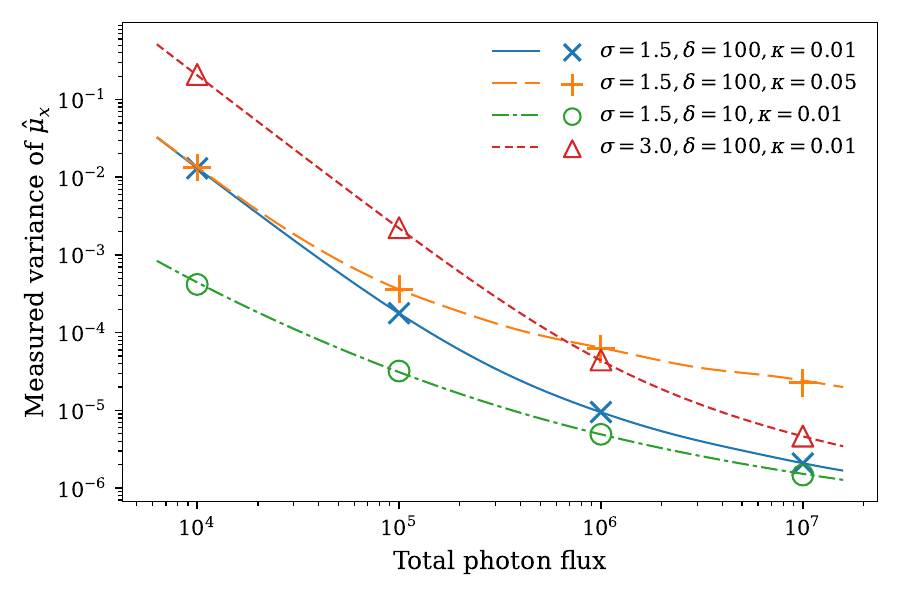}
\caption{
Measured variances of the noise-weighted estimates obtained with four parameter sets. Symbols show the empirical variances from \num{1000} realizations per point, and curves show the corresponding analytical approximations. Colors and line styles match those in \cref{fig:ana:variance:curve}.
// \textbf{ALT text:} Logarithmic plot comparing positional variance across four parameter sets. A broader source gives the largest variance at low photon counts, while larger flat-fielding errors give the largest variance at high counts. Simulation markers closely follow the analytical curves.
}
\label{fig:experiment:validation}
\end{figure}

The results are summarized in \cref{fig:experiment:validation}. The symbols show the measured variances of the noise-weighted estimates. Blue crosses, orange plus symbols, green open circles, and red open triangles represent the reference case, the case with $\kappa = \qty{5}{\percent}$, the case with $\delta = \qty{10}{\electron}$, and the case with $\sigma = \qty{3.0}{pix}$, respectively.

The simulated variances exhibit the different $N_0$ dependences expected from the noise regimes discussed in \cref{sec:ana:uncertainty}. At low photon counts, the cases with $\delta = \qty{100}{\electron}$ show a steep decrease in variance, characteristic of background-noise-dominated behavior. Reducing the background noise to $\delta = \qty{10}{\electron}$ lowers the variance and gives a more gradual decrease at low to intermediate photon counts, consistent with photon-noise-dominated behavior. At high photon counts, the decrease becomes shallower and increasing $\kappa$ raises the variance, as expected when flat-fielding errors dominate. A broader source also gives a larger variance, particularly at low photon counts. These trends qualitatively confirm the expected noise-dependent behavior in the simulations.

The curves in \cref{fig:experiment:validation} show the corresponding analytical predictions evaluated at the input photon counts. Colors and line styles distinguish the parameter sets in the same way as in \cref{fig:ana:variance:curve}. The analytical curves reproduce both the measured variance levels and their dependence on $N_0$ for all four parameter sets. This agreement supports the use of \cref{eq:ana:mux:variance:reduced} over the cases investigated.

\section{Discussion}
\label{sec:discussion}

\subsection{Availability and limitations}
\label{sec:discussion:avail}

In this paper, we present ways to evaluate the approximate performance of positional measurements. In the case where we know the shape of the photon distribution function $\mathcal{F}(x,y)$ and have reasonable estimates of the noise parameters ($\kappa$ and $\delta$), we can estimate the uncertainty of positional measurements using the formula defined by \cref{eq:ana:mux:variance:reduced}. The possible errors introduced by misestimated noise parameters can be evaluated using \cref{eq:ana:mux:var0}. The Monte Carlo experiments in \cref{sec:experiment} support the general variance predictions for Gaussian profiles over the photon counts and noise parameters investigated, spanning the three noise regimes. If the photon distribution function is well approximated by a Gaussian shape, the combined approximation in \cref{eq:ana:approx:total} provides a simpler estimate. Its agreement with the general variance formula is illustrated in \cref{sec:ana:approx}.

Under the assumptions in \cref{sec:setup}, the variance formulae in \cref{eq:ana:mux:var0,eq:ana:mux:variance:reduced} apply to smooth photon distribution functions that are reflection-symmetric about both source-centered coordinate axes. This includes the non-Gaussian diffraction profiles considered in \cref{sec:discussion:app}. For asymmetric profiles, the symmetry-based approximation used in this paper cannot be applied directly, and the bias and variance of the positional estimates require separate evaluation. Our approach also requires sufficiently fine pixel sampling (\cref{eq:pdf:discrete:normalize}). We adopt summation rules and approximations to suppress pixel-quantization effects. If the system is undersampled, where errors due to pixel-quantization effects are not negligible, the proposed formulae may significantly underestimate the uncertainties.

In the formulation, we assume the same photon distribution function for the sources described by a given PSF model. Star-to-star variations associated with source brightness, color, or detector position are not included in the uncertainty calculation. Such variations may introduce additional random or systematic positional errors when a common PSF model is applied. On the scale of a local fitting window, we assume that geometric distortion is weak enough to leave the shape of the photon distribution function effectively unchanged. For bright sources, signal-dependent charge redistribution, such as the brighter--fatter effect, can broaden the recorded profile and introduce correlations between pixel signals. Saturation and any associated charge bleeding can also distort the profile and break its reflection symmetry. The variance calculation also assumes an isolated source. Unmodeled light from neighboring stars that falls within the fitting window can
add photon noise and bias the fitted position. The predicted variance therefore provides an idealized reference for performance evaluation.

\subsection{Application to performance evaluation}
\label{sec:discussion:app}

Finally, we demonstrate a performance evaluation of positional measurements for a hypothetical system. The specifications of the system are listed in \cref{tab:discussion:app:param}. The aperture size, obscuration ratio, effective focal length, and spider configurations are adopted from the latest JASMINE telescope design \citep{kataza_conceptual_2024,isobe_structural_2024}. JASMINE is a satellite telescope designed for precise infrared measurements in low Earth orbit \citep{gouda_infrared_2019}. One of its science goals is infrared astrometry around the Galactic center region \citep{kawata_jasmine_2024}. We computed the photon distribution functions for an in-focus optical system with \texttt{poppy} \citep{perrin_simulating_2012,perrin_updated_2014} using the Fraunhofer approximation, following the procedure used in the JASMINE image simulation \citep{kamizuka_jasmine_2024}.

\begin{figure}[tp]
\centering
\includegraphics[width=0.9\linewidth]{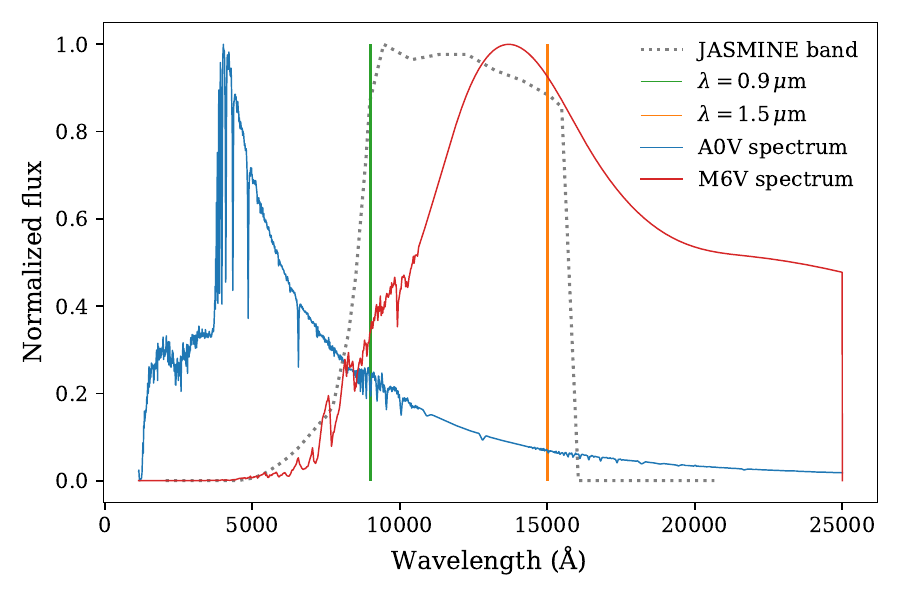}
\caption{
The bandwidth of the JASMINE system and incident spectra. The gray dotted line shows the relative spectral response of the JASMINE system.
// \textbf{ALT text:} Normalized spectra are plotted against wavelength. The detector response is concentrated in the near infrared, where the hotter star's spectrum decreases and the cooler star's spectrum rises to a broad maximum before declining. Two narrow spikes mark the monochromatic sources.
}
\label{fig:discussion:app:spectrum}
\end{figure}

We used four different source spectra: monochromatic light at 0.9 and \qty{1.5}{\micron} and the stellar spectra of the A0V- and M6V-type stars. The stellar spectra were obtained from the ESO spectral library \citep{pickles_stellar_1998}. \cref{fig:discussion:app:spectrum} illustrates the relative spectral response of the hypothetical system and the incident spectra. For each stellar spectrum, we combined monochromatic PSFs using weights given by the source photon spectrum and the adopted relative spectral response of the JASMINE InGaAs detector \citep{miyakawa_performance_2024}. The A0V- and M6V-type spectra were selected as representative blue and red stars, respectively.

To isolate the effect of the optical profile on positional precision, we assumed an idealized detector with a linear detector response and no full-well limit. Charge diffusion and intrapixel sensitivity variations were neglected. At the reference wavelength of \qty{1.3}{\micron}, JASMINE's nominal pixel scale is slightly undersampled \citep{kataza_conceptual_2024}. To sample the photon distribution functions more finely, we adopted a pixel pitch of \qty{5}{\micron}, half of the designed pixel pitch \citep{miyakawa_performance_2024}. The noise parameters were fixed across the four cases.

\begin{table}[t]
\centering
\caption{Optical, sampling, and noise parameters adopted for the hypothetical system}
\label{tab:discussion:app:param}
\begin{tabular}{lll}
\toprule
\multicolumn{1}{c}{Name}
& \multicolumn{1}{c}{Value}
& \multicolumn{1}{c}{Description} \\
\midrule
Aperture ($A$)
& \qty{36}{\centi\meter}
& The diameter of the primary mirror \\
Obscuration ($\eta$)
& \num{0.35}
& The fractional size of the secondary obscuration \\
F-ratio ($F$)
& \num{12.14}
& The ratio of the effective focal length to the aperture diameter \\
Number of supports
& \num{3}
& The number of the secondary supports \\
Spider width
& \qty{5}{mm}
& The width of the secondary supports \\
Pixel size ($\theta$)
& \qty{5}{\micron}
& The side length of the detector pixels \\
Flat-fielding error ($\kappa$)
& \qty{1}{\percent}
& A typical uncertainty of flat-fielding correction \\
Uniform noise ($\delta$)
& \qty{50}{\electron}
& The total background noise (including dark, readout, and stray light) \\
\bottomrule
\end{tabular}
\end{table}

\begin{figure}[tp]
\centering
\includegraphics[width=0.8\linewidth]{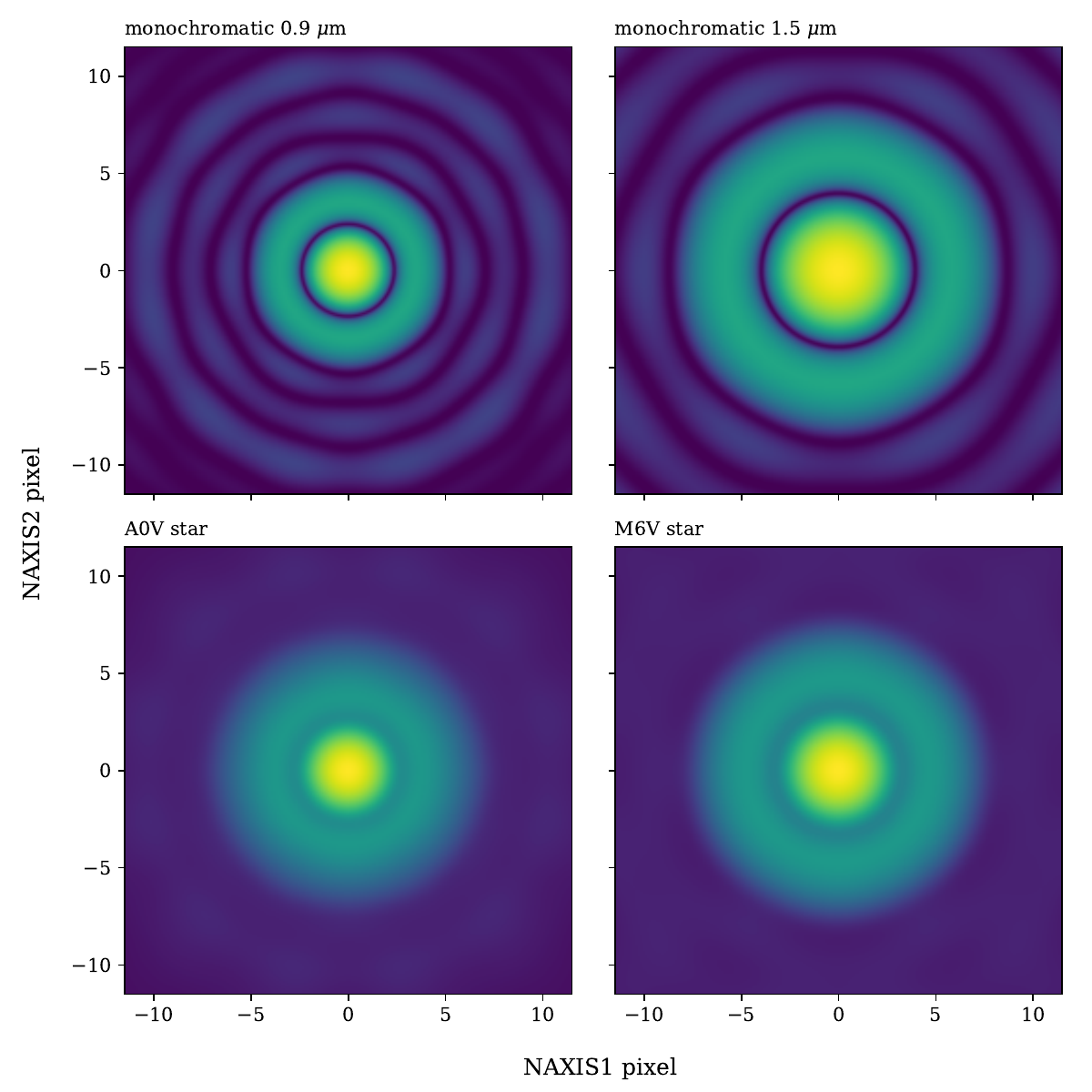}
\caption{
Simulated photon distribution functions shown on the oversampled focal-plane grid. The axes are in units of the adopted \qty{5}{\micron} pixel pitch. The top two panels show the photon distribution functions for monochromatic light at \qty{0.9}{\micron} and \qty{1.5}{\micron}, while the bottom two panels show the photon distribution functions for the stellar spectra of the A0V- and M6V-type stars.
// \textbf{ALT text:} Upper left: a compact central peak surrounded by closely spaced diffraction rings. Upper right: a broader peak with wider rings. Lower left: the hotter star has a compact core with smoothed outer rings. Lower right: the cooler star has a slightly broader profile with similarly smoothed rings.
}
\label{fig:discussion:app:pdf}
\end{figure}

The simulated photon distribution functions are illustrated in \cref{fig:discussion:app:pdf}. In the top two panels, the photon distribution functions for monochromatic light are displayed. The figures show the apparent diffraction patterns. The patterns at \qty{1.5}{\micron} are slightly larger than those at \qty{0.9}{\micron}. The bottom panels show the photon distribution functions for the A0V- and M6V-type spectra. Integrating over wavelength smoothed out most of the fine diffraction ring, leaving the first dark rings visible. The overall shape is slightly larger for the M6V-type spectra.

\begin{figure}[tp]
\centering
\includegraphics[width=0.9\linewidth]{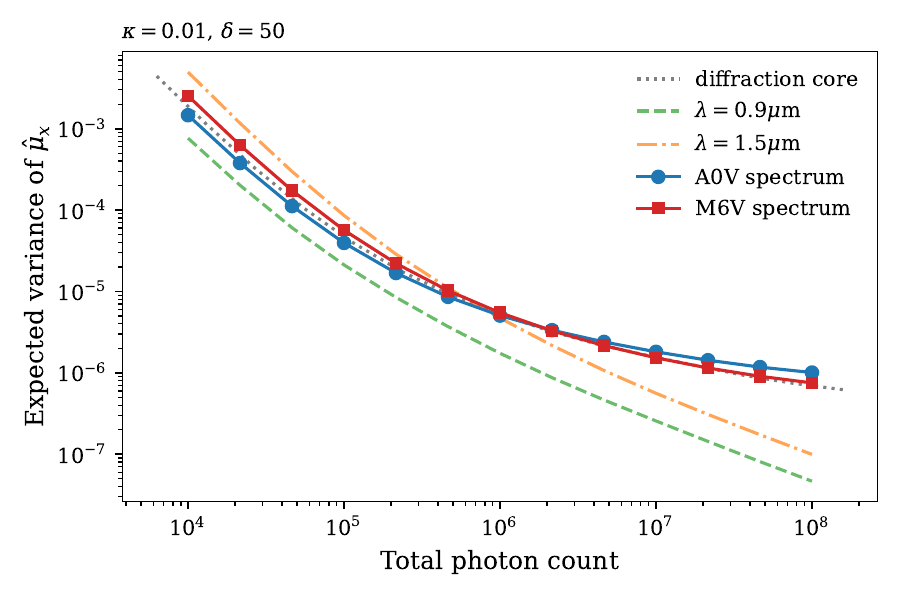}
\caption{
Expected uncertainties for different sources. The green dashed line and orange dot-dashed line indicate the expected performance for monochromatic light, while the lines with the symbols illustrate the expected performance for the stellar sources. The gray dotted line shows the estimate for a Gaussian profile with the FWHM of an unobscured Airy disk at \qty{1.2}{\micron}, approximately the bandpass-averaged wavelength.
// \textbf{ALT text:} Variance decreases with photon count for every spectrum. The two stellar curves flatten and cross at high counts, while monochromatic curves continue declining more steeply. The shorter-wavelength monochromatic source consistently has the lowest variance.
}
\label{fig:discussion:app:jasmine}
\end{figure}

Using the four diffraction PSFs in \cref{fig:discussion:app:pdf}, we evaluated the analytical variance in \cref{eq:ana:mux:variance:reduced} as a function of total photon count, with $\kappa=\qty{1}{\percent}$ and $\delta=\qty{50}{\electron}$. The resulting predictions are shown in \cref{fig:discussion:app:jasmine}. The green dashed and orange dot-dashed lines indicate the results for monochromatic light. The uncertainty predicted at \qty{0.9}{\micron} is smaller than at \qty{1.5}{\micron} across the entire set of photon counts, consistent with the fact that the photon distribution function at \qty{0.9}{\micron} is sharper than at \qty{1.5}{\micron}.

The blue and red solid lines with symbols illustrate the expected uncertainties for the A0V- and M6V-type spectra, respectively. The A0V profile provides better precision in the background-noise-limited regime, whereas the M6V profile performs slightly better in the flat-fielding-error-limited regime. We interpret this reversal as arising primarily from the difference in central-core sharpness: the sharper A0V core concentrates photons into fewer pixels, making flat-fielding errors important in the core at lower total photon counts.

The gray dotted line shows a simplified estimate using a Gaussian profile whose full width at half maximum (FWHM) matches that of an unobscured Airy disk at the bandpass-averaged wavelength of approximately \qty{1.2}{\micron}. Although this Gaussian approximation does not reproduce the full profiles obtained from the stellar spectra, it gives comparable estimates of positional uncertainty for those sources. This comparison suggests that a Gaussian core model can provide a rough estimate of positional precision without a detailed calculation of the diffraction patterns.

For the M6V spectrum, the predicted positional standard deviations are approximately \qty{0.05}{pix}, \qty{0.01}{pix}, and \qty{0.002}{pix} at total photon counts of \num{e4}, \num{e5}, and \num{e6}, respectively. For both stellar spectra, the predicted
positional standard deviation is of order \qty{0.001}{pix} at total photon counts between \num{e7} and \num{e8}. These predictions depend on the assumed noise parameters $\kappa$ and $\delta$. Note that the high-count predictions provide an idealized reference under the assumed linear response. \cref{eq:ana:mux:variance:reduced} and the variance curves in \cref {fig:discussion:app:jasmine} can be a useful tool to convert science requirements into constraints on specifications.

It is worth noting that the monochromatic cases achieve much better performance than the stellar cases in the flat-fielding-error-limited regime. We interpret this advantage as arising from the additional positional information provided by the high-contrast diffraction patterns shown in \cref{fig:discussion:app:pdf}, even when the diffraction core is dominated by flat-fielding errors. These results were obtained under the fine-sampling approximation, assuming that the diffraction patterns are sufficiently well sampled. Under this assumption, the results suggest that the expected uncertainty curve can be controlled by carefully designing the photon distribution function.

\section{Conclusion}
\label{sec:conclusion}

We have developed a practical tool for rapidly estimating the statistical precision of positional measurements under idealized observing conditions. The tool supports parameter searches in instrument design by helping users compare candidate configurations, identify limiting noise sources, and translate scientific requirements into constraints on instrument parameters. The formulation accounts for stochastic photon fluctuations, uniform background noise, and flat-fielding errors. Assuming a known, symmetric photon distribution function, a known expected source photon count, sufficiently fine pixel sampling, and uncorrelated noise contributions, we derive a first-order analytical approximation to the variance of the least-squares positional estimate, \cref{eq:ana:mux:variance:reduced}. The expected uncertainty can therefore be evaluated from the source profile and noise parameters without repeated simulations and profile fits.

For Gaussian profiles, we provide a simpler approximation, \cref{eq:ana:approx:total}, that combines the background-noise-limited, photon-noise-limited, and flat-fielding-error-limited regimes. This expression makes the dependence of positional precision on photon count, image width, and noise levels readily accessible. Numerical experiments with Gaussian profiles support the general variance predictions over the photon counts and noise parameters investigated.

We demonstrate the use of the tool by evaluating a hypothetical observing system with photon distribution functions generated for different incident spectra. For the stellar spectra considered and the adopted optical and noise parameters, the expected positional standard deviation is of order \qty{0.001}{pix} at photon counts of $\sim \numrange{e7}{e8}$. This numerical estimate should be regarded as an idealized reference under the adopted source-profile, sampling, and noise assumptions.

In observational data, detector nonlinearity, the brighter--fatter effect, and, where relevant, charge bleeding from saturated pixels can cause the effective photon distribution function to change shape with source brightness. In some cases, these changes can break the reflection symmetry assumed in our derivation. Our formulation assumes exact subtraction of the mean background signal and accounts for the remaining background fluctuations as noise. In practice, residuals from imperfect background subtraction and contamination from neighboring stars can also affect the inferred position. Future work should extend the formulation to account for these effects and obtain more realistic estimates of positional bias and variance.

\appendix

\subsection*{Acknowledgments}
This research is in part supported by the JASMINE mission team and the Institute of Space and Astronautical Science (ISAS), Japan Aerospace eXploration Agency (JAXA). This research is also supported by the TMT Strategic Development Research Funding from the National Astronomical Observatory of Japan (NAOJ). The author thanks both referees for their careful reading of the manuscript and their constructive feedback. The author is grateful to Dr. Takafumi Kamizuka for giving profound comments and suggestions. This research made use of Astropy, a community-developed core Python package for astronomy \citep{astropy_collaboration_astropy_2013,astropy_collaboration_astropy_2022}. This work also made use of POPPY, an open-source optical propagation library originally developed for the James Webb Space Telescope \citep{perrin_simulating_2012,perrin_updated_2014}. This research uses \texttt{synphot}, a synthetic photometry package in Python \citep{stsci_development_team_synphot_2018}. Part of this research uses NumPy \citep{harris_array_2020}. It also uses SciPy, open-source software for mathematics, science, and engineering \citep{virtanen_scipy_2020}. OpenAI Codex was used to assist with writing code and polishing portions of the manuscript text.

\end{document}